\documentclass[journal,twoside,web]{ieeecolor}
\usepackage{tmi}
\usepackage{cite} 
\usepackage{amsmath,amssymb,amsfonts}
\usepackage{algorithmic}
\usepackage{graphicx}
\usepackage{textcomp}
\usepackage{siunitx}

\usepackage{hyperref}
\usepackage[utf8]{inputenc}
\usepackage{float}
\usepackage{booktabs}
\usepackage{algorithm}
\usepackage{array}
\usepackage[caption=false,font=normalsize,labelfont=sf,textfont=sf]{subfig}
\usepackage{textcomp}
\usepackage{stfloats}
\usepackage{url}
\usepackage{soul}
\usepackage{tabularx}
\soulregister\cite7
\soulregister\ref7
\soulregister\eqref7

\usepackage{xcolor} 
\usepackage{multirow}
\sethlcolor{yellow}
\usepackage{verbatim}

\def\BibTeX{{\rm B\kern-.05em{\sc i\kern-.025em b}\kern-.08em
    T\kern-.1667em\lower.7ex\hbox{E}\kern-.125emX}}
\begin{document}
\title{Finite Element Modeling of Gliomas from Multimodal MRI for Biomechanical Analysis}
\author{Enamul H. Bhuiyan, and Md Mazder Rahman
\thanks{E. H. Bhuiyan is now with the Center for Magnetic Resonance Research, College of Medicine, University of Illinois Chicago, IL 60612, USA (e-mail: bhuiyan@uic.edu).}
\thanks{Md Mazder Rahman is with the Department of Computer Science and Engineering, University of New Brunswick, Fredericton, NB 8140, Canada (e-mail:mazderunb@gmail.com). }}

\maketitle
\pagestyle{empty}
\thispagestyle{empty}

\begin{abstract}
Patient-specific biomechanical modeling is becoming more important in neurosurgical oncology. Gliomas disrupt brain mechanics, causing deformation, mass effect, and infiltration that complicate surgery, therapy planning, and outcome prediction. Capturing these biomechanical changes is essential for individualized characterization. To develop a voxel-consistent MRI-to-FEA pipeline that converts MRI masks into high-quality meshes and performs patient-specific biomechanical modeling to estimate glioma stress and stiffness to understand the tumor Biomechanics.  Our methods combine a Python-based image-to-mesh stage with a C++ and modular finite element analysis (MFEM)-based solver. We developed an MRI-to-finite element analysis (FEA) framework that combines deep learning-based segmentation with biomechanical modeling. We analyzed 100 Erasmus Glioma cases to convert the segmentation masks into anatomically constrained meshes. Linear elasticity simulations in MFEM calculated displacement, stress, strain, and strain energy distributions. We estimated apparent stiffness and compared it to experimental values from magnetic resonance elastography (MRE, 1.1–3.8 kPa) and atomic force microscopy (AFM, 0.05--1.1 kPa). Estimated stiffness (mean: 0.087 microscale; 1.06 kPa macroscale) aligned with MR elastography and AFM benchmarks, confirming the biomechanical validity. The derived stiffness values matched the ranges reported for MRE and AFM. This physics-informed pipeline enables estimation of interpretable biomechanical properties, offering a scalable, noninvasive, and clinically translatable virtual MRE tool for glioma assessment, with further validation.
\end{abstract}

\begin{IEEEkeywords}
MRI, Glioma, Biomechanics, Finite Element Analysis, Biomechanical modeling, Biomechanical properties, Tumor mechanics
\end{IEEEkeywords}

\section{Introduction}
\label{sec:introduction}
Brain tumors substantially reshape the mechanical environment of the brain~\cite{clatz2005realistic,lipkova2022modelling,mohamed2005finite}. Particularly, gliomas generate mass effect~\cite{hogea2008image}, pressure gradient~\cite{lipkova2022modelling}, and mechanical stress that deform adjacent brain structures~\cite{seano2019solid}. This deformation complicates surgical planning, intraoperative navigation, and outcome prediction~\cite{nia2025solid}. Quantifying the biomechanical behavior of tumors can thus provide insights into disease progression and aid in the development of personalized treatment strategies~\cite{peng2025biomechanics}.

Finite element analysis (FEA) has been widely adopted in biomechanics to model soft tissue deformation~\cite{mohamed2005finite, clatz2005realistic}. However, few studies have demonstrated a reproducible workflow for directly converting clinical imaging into mechanical simulations of brain tumors~\cite{nispel2025mri, clatz2005realistic}. We propose a computational method to bridge this gap, producing high-resolution meshes from magnetic resonance imaging (MRI) segmentations and simulating elasticity-driven tumor deformation

Gliomas are the most prevalent and aggressive type of primary brain tumors, characterized by infiltrative growth, heterogeneous morphology, and significant inter-patient variability~\cite{osborn20222021}. Accurate assessment of their biomechanical impact on surrounding brain tissue is essential for understanding mass effect, planning surgical interventions, and monitoring therapeutic response.

Though biopsy remains the gold standard, MRI remains a standard modality for glioma diagnosis and characterization. However, traditional radiological assessments often rely on visual inspection or radiomics, which, while valuable, may fail to capture the underlying biophysical interactions between the tumor and surrounding brain structures~\cite{aerts2014decoding}. Recent advances in deep learning have significantly improved tumor segmentation~\cite{isensee2021nnu}, but image-derived features alone may not be sufficient to model tissue deformation or predict clinical outcomes. Svensson et al. ~\cite{svensson2023mr} found that in glioma, regions of increased stiffness correlate with specific extracellular matrix (ECM) reorganization, linking mechanical metrics to histological features.

FEA provides a physics-based framework for simulating tissue deformation induced by tumor growth and mass effect. FEA enables spatial quantification of stress, strain, and displacement fields in patient-specific anatomical contexts, thereby revealing mechanical properties that may reflect tumor aggressiveness and infiltration behavior~\cite{miga2016computational, wittek2007patient, ghahramani2024heterogeneous}. Notably, recent studies have demonstrated the integration of MRI-derived tumor geometry into biomechanical models to predict glioblastoma progression~\cite{ghahramani2024heterogeneous}.

Despite its potential, the application of FEA in glioma research remains underexplored, particularly in combination with state-of-the-art deep learning segmentation and multi-modal imaging. In this work, we present a novel computational pipeline that integrates MRI-based patient-specific finite element modeling to characterize the biomechanical footprint of gliomas. We extract interpretable stress and deformation features from FEA simulations and compare with the state-of-the-art MRE.

This framework aims to build on these advances by developing a pipeline that integrates computational biomechanics, anatomically constrained meshing, assignment of region-specific mechanical properties, and finite element (FE) simulation of stress, strain, and displacement under tumor growth-like boundary conditions. We then extract biomechanical properties (e.g., von Mises stress, principal stress, glioma stiffness, and $\gamma$-field ) and validate them against magnetic resonance elastrography (MRE) and atomic force microscopy (AFM) benchmarks to assess their potential to characterize invasiveness and mass effect beyond radiomics.

\section{Related Works}

Biomechanical modeling of brain tumors has attracted increasing attention due to its potential to provide interpretable, physics-grounded insights into tumor progression and brain deformation. Several studies have employed FEA to simulate glioma-induced stress and brain displacement~\cite{miga2016computational, wittek2007patient}, contributing to improved understanding of tumor mass effect and intraoperative brain shift~\cite{nimsky2000quantification}. Recent efforts have sought to couple FEA with imaging data to personalize simulations. Mohamed et al.~\cite{mohamed2006deformable} used patient-specific imaging to construct finite element methods (FEMs) that estimate glioma-induced tissue displacement, while Sorribes et al.~\cite{sorribes2019biomechanical} modeled tumor expansion as a biomechanical growth problem. Ghahramani and Bavi~\cite{ghahramani2024heterogeneous} proposed a chemo-mechanical FEM framework for glioblastoma that incorporates drug diffusion and therapy response, highlighting the translational potential of integrated multiphysics approaches. Complementary reviews emphasize that nonlinear FEM, heterogeneous tissue properties, and patient-specific calibration are essential for clinically relevant brain biomechanical simulations~\cite{miller2019biomechanical, miga2016computational}. More recent models have also accounted for tumor mass effect and intracranial pressure dynamics, providing quantitative predictions of midline shift and risk of cognitive impairment~\cite{lipkova2022modelling}. In parallel, finite element studies have been extended beyond growth mechanics to therapeutic contexts; for example, Yang et al.~\cite{yang2022skull} demonstrated how skull remodeling can modulate tumor-treating fields, underscoring the versatility of biomechanics in treatment planning.

MRE has emerged as the most widely adopted noninvasive approach to probe glioma stiffness. Pepin et al.~\cite{pepin2018mr, murphy2019mr} demonstrated that gliomas exhibit reduced stiffness compared with normal-appearing white matter, with stiffness correlating to IDH1 mutation status. Svensson et al.~\cite{svensson2023mr} linked stiffness heterogeneity to extracellular matrix remodeling, suggesting that biomechanical alterations may serve as imaging biomarkers. Systematic reviews further emphasize the potential of MRE in surgical planning and treatment monitoring~\cite{arani2021harnessing}, while also noting substantial overlap in shear modulus values across tumor types that limits purely diagnostic applications~\cite{bunevicius2020mr}. These findings reinforce the importance of multimodal validation when translating MRE biomarkers into clinical workflows.

At the microscale, AFM provides high-resolution mechanical characterization. Glioma tissues are consistently softer than surrounding parenchyma, with stiffness values in the range of 0.05--1.10 kPa~\cite{fovargue2020towards, bhargav2022mechanical}. Studies have demonstrated significant intratumoral heterogeneity: for example, Masud et al. found differences in stiffness and viscoelasticity across glioblastoma cell lines (T98G vs. U87 MG) using AFM, indicating that one line is stiffer and more viscous than the other~\cite{masud2025exploring}. Andolfi et al.~\cite{andolfi2014investigation} showed that glioma-initiating stem cells are softer than glioma-associated stem cells, again highlighting cell-scale heterogeneity. More broadly, comparative studies have shown that measurement technique strongly influences reported modulus values, with indentation consistently yielding lower estimates than tensile methods~\cite{mckee2011indentation}. Reviews by Budday et al. further position the brain as an ultrasoft, viscoelastic, and heterogeneous material, with properties spanning multiple spatial and temporal scales~\cite{budday2019fifty}.

\begin{table*}[htbp]
\centering
\caption{Benchmark of the biomechanical properties ranges of brain and glioma tissue across different non-FEA measurement methods.}
\label{tab:moduli_ranges}
\begin{tabular}{llll}
\toprule
\textbf{Quantity} & \textbf{Method} & \textbf{Typical range} & \textbf{Notes} \\
\midrule
Young’s modulus (macro) & Derived from MRE ($E^{\prime} \approx 3G^{\prime}$) & 1.5--7.5 kPa & Adult brain/tumor, 30--60 Hz \\
Shear modulus magnitude $|G^{*}|$ & MRE & 1.1--3.8 kPa & Glioma is often softer than NAWM \\
Storage modulus $G^{\prime}$ & MRE & 0.5--2.5 kPa & Frequency dependent \\
Loss modulus $G^{\prime\prime}$ & MRE & 0.2--1.5 kPa & Frequency dependent \\
Young’s modulus (micro) & AFM/indentation & 0.05--1.1 kPa & Cells / micro-tissue patches \\
\bottomrule
\end{tabular}
\end{table*}

Integrating MRI with FEA modeling has become a key approach for advancing glioma research. This combination connects biological dynamics with biomechanics. Angeli and Stylianopoulos~\cite{angeli2016biphasic} created a biphasic poroelastic framework. Their work showed how tumor-induced solid stresses and interstitial fluid pressures affect proliferation and tissue deformation. Subramanian et al.~\cite{subramanian2019simulation} built on this by adding a multispecies reaction, advection, and diffusion model linked to elasticity. This model captured key MRI features of glioblastomas, such as necrotic cores, proliferative rims, edema, and mass effect. Patient-specific methods have further promoted growth in the field. Abdolkarimzadeh et al.~\cite{abdolkarimzadeh2021inverse} reconstructed variable pressure boundaries using pre- and post-operative MRI through inverse FE optimization. Meanwhile, Lipková et al.~\cite{lipkova2022modelling} connected growth and mechanics to forecast intracranial pressure distributions in individual anatomy. There has also been significant progress in methodology. Tzirakis et al.~\cite{tzirakis2023adaptive} introduced an adaptive semi-implicit FE solver for strong, high-performance simulations. In another study, Ghafouri and Biros~\cite{ghafouri2024single} suggested a single-scan multiparametric MRI calibration framework for estimating parameters in multispecies mass-effect models. More recently, Ghahramani and Bavi~\cite{ghahramani2024heterogeneous} incorporated heterogeneous MRI-derived material properties into FE simulations, which improved predictions of glioblastoma progression. Overall, these studies indicate a shift towards MRI-driven, biomechanics-aware modeling. This approach enables the identification of quantitative biomarkers that promise better prognostication and therapy planning.

Despite these advances, there is no physics-informed pipeline that directly integrates deep learning–based tumor segmentation, anatomically constrained FE mesh generation, and validation of simulation-derived stiffness against both MRE and AFM. Our method addresses this gap by presenting an MRI-to-FEA workflow that derives interpretable biomechanical properties and demonstrates their complementary value to conventional MRE. By explicitly fusing biomechanical properties, we introduce the concept of “biomechanical features,” providing a comprehensive, physics-informed imaging pipeline that couples patient-specific FEM with deep learning segmentation. This new paradigm enables interpretable and quantitative tumor characterization that may enhance risk stratification, surgical planning, and treatment monitoring.

\section{Materials and Methods}

\begin{figure}[!htbp]
    \centering
    \includegraphics[width=\linewidth]{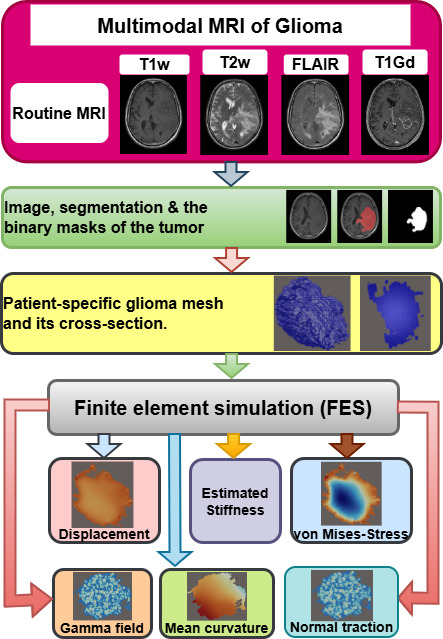}
    \caption{Schematic of the end-to-end MRI-to-FEA framework for glioma biomechanics. The pipeline integrates multimodal MRI, deep learning-based tumor segmentation, anatomically constrained mesh generation, and finite element simulation to derive patient-specific biomechanical fields. The resulting outputs include displacement, stress distributions, and quantitative biomarkers (stiffness, $\gamma$ field, curvature, and normal traction), enabling interpretable and physics-informed characterization of tumor-induced brain deformation.}
    \label{FIG:fig1}
\end{figure}

This study developed a physics-informed MRI-to-FEA pipeline that integrates multimodal imaging, anatomically constrained mesh generation, and finite-element simulations to quantify biomechanical alterations induced by gliomas. The following subsections provide a detailed description of the dataset, preprocessing, mesh generation, boundary conditions, simulation setup, and post-processing steps.  The workflow is summarized in the Fig.~\ref{FIG:fig1}

\subsection{Data Source}

\begin{figure}[!htbp]
    \centering
    \includegraphics[width=\linewidth]{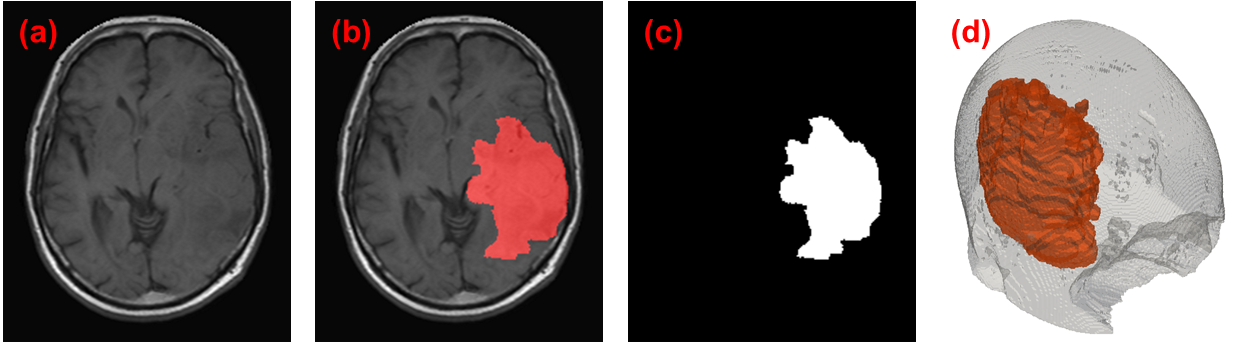}
    \caption{An example of an axial slice from the MRI-to-FEA pipeline. (a) A T1-weighted MRI slice, (b) the corresponding binary tumor segmentation mask, and (c) overlay of the tumor mask on the MRI slice, (d) Brain surface, tumor surface mesh, and tetrahedral mesh.}
    \label{FIG:fig2}
\end{figure}

This study utilizes the IRB-approved Erasmus Mundus Glioma Dataset (EGD), a publicly available, multi-institutional dataset that includes preoperative multimodal MRI scans of 774 patients with gliomas~\cite{sr2021erasmus}. Each subject contains co-registered T1-weighted (T1), T2-weighted (T2), FLAIR, and contrast-enhanced T1-weighted (T1Gd) images, accompanied by clinical metadata and, where available, histopathological grading. We analyzed 100 cases with expert-validated manual delineations to ensure high annotation fidelity.  Voxel-wise masks were used for biomechanical modeling. The pipeline is fully compatible with machine learning-based segmentation. The input MRI, segmentation mask, and overlay used for mesh generation are shown in Fig.~\ref{FIG:fig2}.

\subsection{Image Preprocessing}
Preprocessing was performed to ensure anatomical fidelity, numerical stability, and compatibility with downstream finite element mesh generation. The following steps were applied systematically to all patient datasets:

Tumor and brain tissue segmentation masks were converted into surface meshes using the marching cubes algorithm. This transformation from voxel space to STL representations allowed precise delineation of anatomical boundaries, preserving morphological details such as tumor irregularity and peritumoral edema distribution.

Raw STL surfaces often contained defects such as holes, non-manifold edges, and disconnected fragments. To address these, Trimesh was employed for automatic surface repair, topology correction, and smoothing. This ensured watertight geometries suitable for tetrahedral meshing, while maintaining anatomical accuracy at tumor--brain interfaces.

Each processed mesh was visually inspected to confirm the absence of artifacts and topological errors. Meshes were further standardized by aligning to a common patient-specific coordinate system across the cohort.

\subsection{Surface Mesh Generation}
The binary mask was converted to a triangular surface mesh using an isosurface extraction algorithm (e.g., the marching cubes algorithm). Postprocessing of the mesh included cleaning, hole filling, and decimation to remove artifacts and ensure watertightness. The output was a high-quality surface representation of the tumor and brain geometry.

\subsection{Volume Mesh Generation}
The surface mesh was tetrahedralized using Gmsh to generate a conforming 3D volume mesh. Material attributes were assigned to the mesh elements, with the tumor labeled as attribute 1 and the surrounding brain regions assigned other attribute values. This labeling was essential for differentiating tissue properties in the finite element analysis.

Patient-specific tetrahedral meshes were created from MRI-derived segmentation masks using a multi-step process to ensure accurate anatomy and stability. First, binary tumor and brain masks were resampled to a $(1\times 1\times 1)$ {mm}$^3$ isotropic resolution with SimpleITK~\cite{yaniv2018simpleitk} to standardize voxel voxel dimensions across subjects and imaging modalities, thereby reducing interpolation artifacts and ensuring consistent geometry for subsequent surface extraction. Then, surface representations were extracted from the volumetric masks using the marching cubes algorithm (PyVista/VTK)~\cite{sullivan2019pyvista, lorensen1998marching}, resulting in triangulated STL surfaces that retained fine details of tumor irregularity and surrounding edema.

Raw STL surfaces often have defects such as holes, non-manifold edges, and disconnected fragments. These issues were automatically fixed using Trimesh, which removed bad faces, kept the largest connected part, and ensured the surfaces were watertight. These cleaning steps were crucial to prevent poorly shaped tetrahedra during volume meshing.

The cleaned STL surfaces were then imported into Gmsh to generate the tetrahedral mesh~\cite{geuzaine2009gmsh}. Physical groups were assigned to anatomical areas (tumor, edema, and brain tissue), enabling later specific material property assignments. Mesh resolution was controlled using adaptive characteristic lengths. Finer elements were used at the tumor--brain interface to capture sharp stress and strain changes, while coarser elements were applied in outer regions to keep computations efficient. This strategy ensured smooth surface reconstruction, reduced element distortion, and followed established methods in brain biomechanics modeling ~\cite{wittek2007patient, miga2016computational}.

Lastly, the meshes were exported in the MSH v2.2 format and converted to VTU format using Meshio, ensuring compatibility with finite element solvers and visualization tools. A visual check confirmed both topological validity and anatomical accuracy for each patient-specific mesh. The resulting high-resolution meshes, typically consisting of about 18 million tetrahedral elements, provided a solid computational basis for upcoming biomechanical simulations.

\subsection{Boundary Conditions}

To replicate the mass effect caused by gliomas, we applied physiological boundary conditions to the finite element models. We fixed the inferior boundary, which corresponds to the brainstem and cranial base, to mimic the support provided by rigid structures. We also applied an outward pressure load within the tumor core to simulate growth-driven expansion. All regions were modeled as nearly incompressible elastic materials with a Poisson’s ratio of 0.48, which matches reported values for brain tissue. Young’s modulus varied from 1 to 10 kPa based on the type of tissue. This setup allowed stress and displacement fields to spread through the parenchyma. It captured localized deformation at the tumor-brain interface and global tissue shifts. The boundary conditions ensured numerical stability and maintained physiological accuracy, similar to previous biomechanical modeling methods~\cite{mohamed2006deformable, wittek2007patient}. Unlike MRE, which uses external harmonic excitation, or AFM, which measures microscale indentation, our boundary conditions were intended to replicate realistic tumor-driven loading patterns within a whole-brain context.

Each region was modeled as an isotropic, nearly incompressible elastic material. Biomechanical parameters (Young’s modulus and Poisson’s ratio) were adopted from literature-based values:

\begin{table}[t]
\centering
\caption{Summary of simulation input parameters on the finite element mesh.}
\label{tab:fe_params}
\setlength{\tabcolsep}{3pt}
\renewcommand{\arraystretch}{1.15}
\small
\begin{tabularx}{\columnwidth}{@{}>{\raggedright\arraybackslash}X c >{\raggedleft\arraybackslash}p{0.20\columnwidth}@{}}
\toprule
\textbf{Item} & \textbf{Symbol} & \textbf{Value} \\
\midrule
Model length along load direction & $L$ & \SI{10}{\milli\metre} \\
Applied displacement on the loaded face & $\Delta u$ & \SI{1}{\milli\metre} \\
Body force & $S_F$ & \SI{0.013}{\newton\per\milli\metre\cubed} \\
Loaded face area & $S_A$ & \SI{1}{\milli\metre\squared} \\
Lateral strain & $\epsilon_L$ & \num{0.05} \\
Young's modulus (macro; solver input) & $E$ & \SI{15}{\kilo\pascal} \\
Poisson's ratio (used) & $\nu$ & \num{0.48} \\
\bottomrule
\end{tabularx}
\end{table}

The brainstem was fixed at the lower boundary, and intratumoral pressure was applied to the tumor core to simulate mass effect and growth-induced deformation. A static, nonlinear elasticity formulation was employed.

\subsection{Finite Element Simulation}

A finite element space based on first-order H1 elements was defined to represent the displacement field. Boundary conditions were applied, including fixed displacements along the outer skull boundary and prescribed loading conditions in the tumor/brain regions. This setup provided the basis for assembling the linear elasticity system. Finite element simulations were conducted using finite elements for biomechanics \textbf{(FEBio)} and cross-validated with \textbf{FEniCS} to ensure numerical consistency. The models solved the linear elasticity equations to compute displacement, von Mises stress, and principal strain fields, providing quantitative measures of tumor-induced deformation. To further capture localized biomechanical interactions, tumor--brain interface stress and strain energy density were derived as secondary outputs. Tetrahedral meshes generated in \textbf{Gmsh} were assigned region-specific material properties, with the tumor core designated as a physical volume, and subsequently exported in \textbf{MSH v2.2} format for compatibility with modular finite element methods \textbf{MFEM} solvers.  

The governing equations were formulated as:
\begin{equation}
\nabla \cdot \boldsymbol{\sigma}(\mathbf{u}) = \mathbf{f},
\end{equation}
where $f$ is the body force vector. The stress tensor $\sigma$ is related to strain $\varepsilon$ by Hooke’s law. With the constitutive relation:
\begin{equation}
\boldsymbol{\sigma} = 2\mu \boldsymbol{\varepsilon} + \lambda \, \text{tr}(\boldsymbol{\varepsilon}) \mathbf{I},
\end{equation}
where $\lambda$ and $\mu$ are Lamé parameters:
\begin{equation}
\mu = \frac{E}{2(1+\nu)}, \quad \lambda = \frac{E\nu}{(1+\nu)(1-2\nu)},
\end{equation}
with $E$ denoting Young’s modulus and $\nu$ the Poisson’s ratio.  

The strain tensor is defined as:
\begin{equation}
\varepsilon = \frac{1}{2} (\nabla u + \nabla u^T),
\end{equation}
with $u$ the displacement vector.

Boundary conditions were imposed as follows:  
\begin{itemize}
    \item Dirichlet constraint (zero displacement) on the inferior boundary corresponding to the brainstem and cranial base,  
    \item Prescribed outward pressure load on the tumor core to approximate growth-driven expansion.  
\end{itemize}

This formulation ensured stable convergence, high spatial resolution, and reproducibility across simulations, enabling reliable characterization of glioma-induced mechanical alterations. The solver computed displacement, von Mises stress, and reaction forces.

\subsection{Postprocessing}
The computed displacement and stress fields, along with derived quantities such as strain energy, were exported in the Visualization Toolkit (VTK) format for visualization in ParaView. Summary statistics (minimum, maximum, mean, standard deviation) of displacement and stress were computed both globally and within the tumor region. Displacement and stress fields were visualized in \textbf{ParaView} to facilitate both qualitative interpretation and quantitative analysis. Reaction forces and average displacements were extracted from the simulation outputs, and an apparent stiffness was computed by relating the applied load to the measured deformation. The effective Young’s modulus was estimated as:
\begin{equation}
E_{\text{eff}} = \frac{F_x}{A \cdot \bar{u}_x},
\end{equation}
where $F_x$ is the total reaction force on the loaded surface, $A$ is the corresponding surface area, and $\bar{u}_x$ is the average displacement in the loading direction. This postprocessing strategy enabled robust quantification of macroscopic stiffness while preserving spatial information on localized tumor--brain mechanical interactions.

\subsection{System Assembly and Solver}
The linear elasticity bilinear form was assembled to generate the global stiffness matrix (\textbf{A}), while the external loading conditions were encoded in the right-hand-side vector (B). Together, these defined the sparse linear system of equations \textbf{A}X = \textbf{B}, where X represents the nodal displacement vector. The elasticity problem was solved using the Preconditioned Conjugate Gradient (PCG) method with a Gauss–Seidel smoother as preconditioner. Solver settings included a relative tolerance of $1e^{-12}$ and a maximum of 1000 iterations. In the presented simulation, convergence was reached after approximately 720 iterations with a residual norm on the order of $1e^{-15}$.

\subsection{Stress and Energy Computation}
After computing displacements, the strain tensor was derived and used to calculate the von Mises stress field. Elastic strain energy was evaluated by integrating the energy density over the entire domain and over the tumor region separately. This allowed for quantification of the tumor’s effective stiffness.

\subsection{Biomechanical Outputs}
Computational biomechanics, particularly FE methods, enables the simulation of tissue response to mechanical loading. The governing principles are rooted in continuum mechanics:
\begin{equation}
\sigma_{ij} = C_{ijkl} \, \varepsilon_{kl}
\end{equation}
where $\sigma_{ij}$ is the stress tensor, $C_{ijkl}$ is the elasticity tensor, and $\varepsilon_{kl}$ is the strain tensor.  

The von Mises stress, commonly used as a yield criterion, is given by:
\footnotesize
\begin{equation}
\sigma_v = \sqrt{\tfrac{1}{2}\left[(\sigma_{xx}-\sigma_{yy})^2 + (\sigma_{yy}-\sigma_{zz})^2 + (\sigma_{zz}-\sigma_{xx})^2 \right] + 3(\tau_{xy}^2+\tau_{yz}^2+\tau_{zx}^2)}.
\end{equation}
\normalsize

The total elastic strain energy of the system is:
\begin{equation}
U = \tfrac{1}{2} \int_\Omega \sigma : \varepsilon \, dV.
\end{equation}
Tumor stiffness is approximated as the average strain energy density within the tumor volume:
\begin{equation}
k_{tumor} = \frac{U}{V_{tumor}}.
\end{equation}

\section{Results}
The pipeline produced meshes with \textasciitilde 1 million elements, yielding \textasciitilde 4 million unknowns. The PCG solver converged in ~60 iterations. Displacement fields showed localized deformation near boundaries with a maximum displacement of ~34 units. Von Mises stress distribution showed high stress concentration in the tumor core (~1400 units). An effective Young's modulus was successfully estimated.

\begin{figure}[!htbp]
    \centering
    \includegraphics[width=\linewidth]{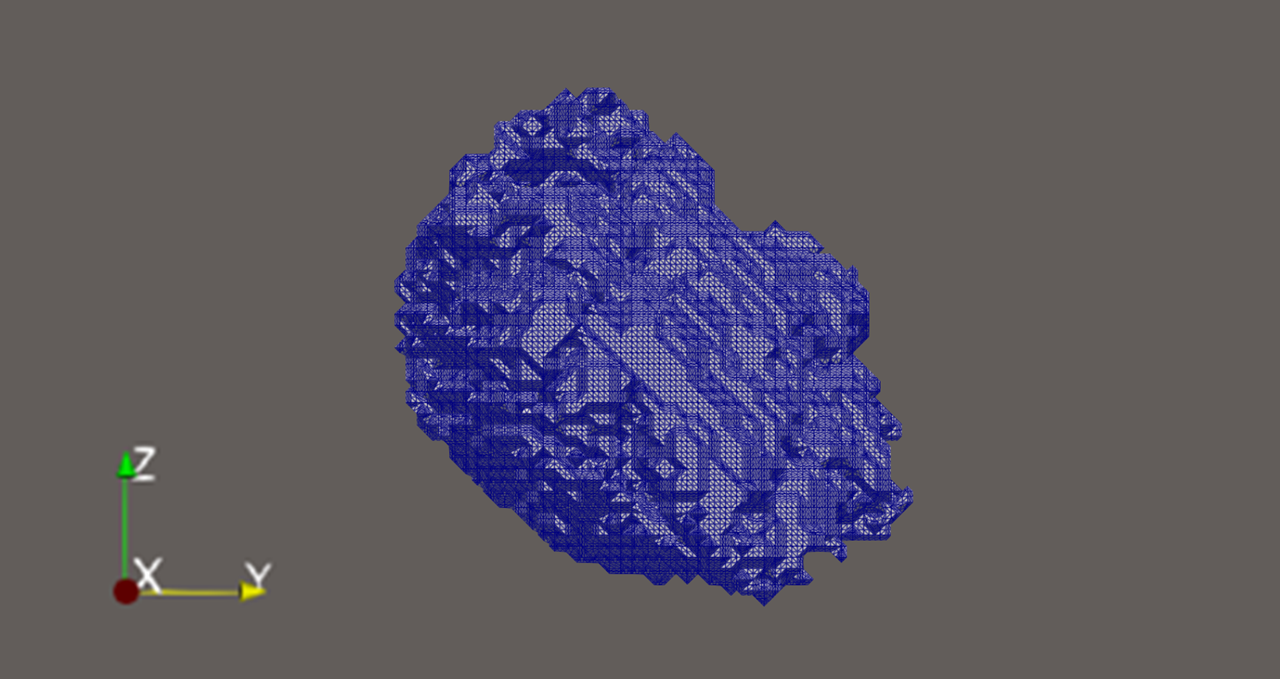}
    \caption{Tetrahedral finite element mesh of a patient-specific glioma derived from MRI segmentation. The anatomically constrained discretization preserves tumor, edema, and surrounding parenchyma, allowing region-specific assignment of mechanical properties. This high-resolution mesh provides the computational basis for finite element simulations that quantify stress, strain, and displacement fields characterizing the biomechanical footprint of gliomas.}
    \label{FIG:fig3}
\end{figure}

The patient-specific mesh generated from multimodal MRI segmentations achieved high element density while preserving anatomical fidelity at tumor--brain interfaces (Fig.~\ref{FIG:fig3}). With nearly 18 million tetrahedral cells and over 3 million nodes, the discretization provided sufficient resolution to capture steep stress and strain gradients expected near pathological boundaries. The mesh quality ensured numerical stability in finite element simulations while maintaining the geometric detail necessary for accurate biomechanical characterization of glioma-induced deformation

\subsection{Biomechanical Simulation Outputs}

Finite element simulations revealed distinct deformation patterns associated with tumor grade, location, and volume. High-grade gliomas consistently exhibited elevated von Mises stress and principal strain around tumor boundaries and adjacent white matter.

Stress heatmaps aligned closely with anatomical landmarks such as sulci and ventricles, highlighting biomechanical effects not readily visible in raw MRI~\cite{mohamed2006deformable,wittek2007patient}.

\begin{table*}[htbp]
\centering
\caption{Summary of key biomechanical quantities obtained from finite element simulations compared with standard reference values.}
\label{tab:biomech_results}
\begin{tabular}{lll}
\toprule
\textbf{Quantity} & \textbf{Symbol} & \textbf{Value (units)} / \textbf{Standard Value} \\
\midrule
Global displacement            & $D_{g}$        & 0.085 mm \quad (0.1--2 mm) \\
Tumor region displacement      & $D_{t}$        & 0.085 mm \quad (0.1--2 mm) \\
Global von Mises stress        & $\sigma_{vM}$  & 1.06 kPa \quad (1--10 kPa typical) \\
Tumor von Mises stress         & $\sigma_{vM}$  & 1.06 kPa \quad (1--10 kPa typical) \\
Max displacement magnitude     & $\lvert u \rvert_{\max}$ & 0.56 mm \quad (0.1--2 mm) \\
Strain energy (total)          & $U$            & 36.56 \quad (unitless or N·mm) \\
Young’s modulus / Estimated tumor stiffness (micro) 
                               & $E_{\text{out}}$ & 0.087 kPa \quad (0.05--1.1 kPa, AFM micro-scale) \\
\bottomrule
\end{tabular}
\end{table*}

\begin{figure}[!htbp]
    \centering
    \includegraphics[width=\linewidth]{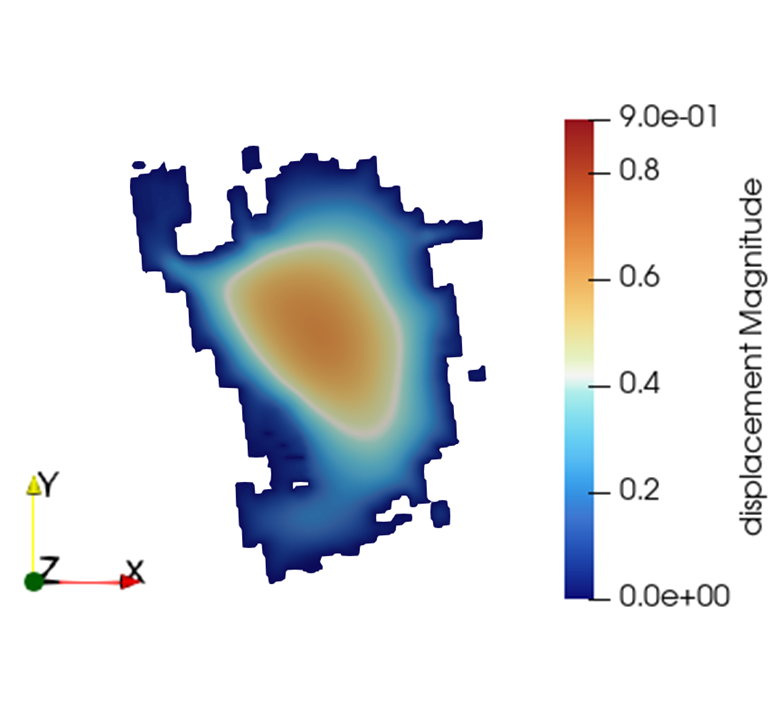}
    \caption{Displacement magnitude field from finite element simulation of a patient-specific glioma model. Warm colors (yellow–red) denote regions of high deformation concentrated near the tumor core, while cooler regions (blue) indicate mechanically stable tissue. The MRI-derived mesh with assigned elastic properties enables quantification of deformation patterns, which serve as the basis for extracting biomechanical properties.}
    \label{FIG:fig4}
\end{figure}

The finite element analysis produced a spatial map of displacement magnitudes across the patient-specific tumor--brain model (Fig.~\ref{FIG:fig4}). Maximal displacements were localized within and around the tumor bulk, with deformation gradually tapering into surrounding parenchyma. Regions adjacent to peritumoral edema exhibited intermediate displacement, whereas areas farther from the lesion remained mechanically stable. This gradient reflects the characteristic mass effect of gliomas, in which localized tumor expansion induces heterogeneous mechanical loading of neighboring brain tissue. The finite element analysis revealed heterogeneous displacement patterns within the tumor–brain system. The largest deformations were concentrated around the tumor core and tapered gradually into the surrounding parenchyma. This gradient illustrates the characteristic mass effect induced by gliomas, where local tumor expansion exerts uneven mechanical loading on adjacent brain tissue. Such spatially resolved displacement maps provide clinically relevant insights into how tumor morphology influences regional brain deformation.

\begin{figure}[!htbp]
    \centering
    \includegraphics[width=\linewidth]{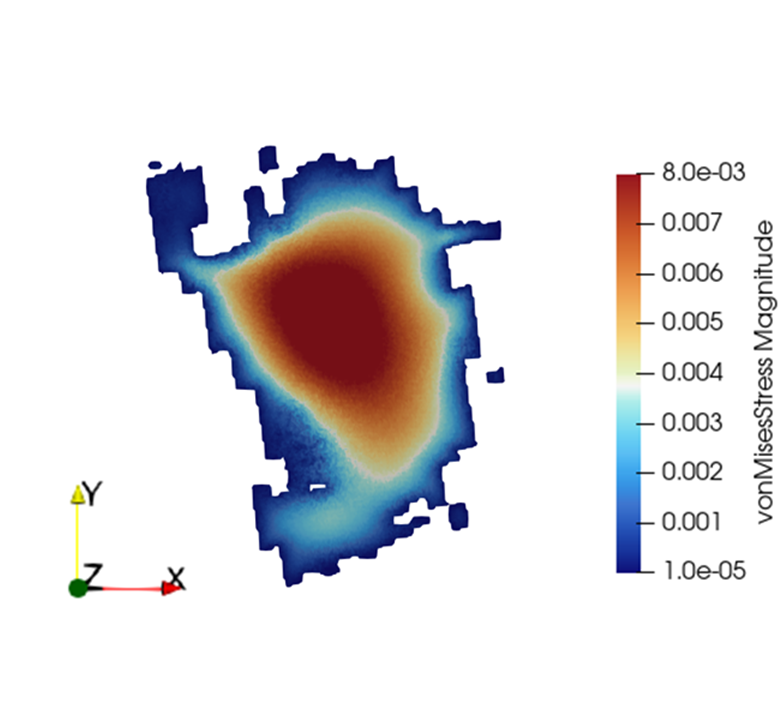}
    \caption{Von Mises stress distribution obtained from finite element simulation of the patient-specific glioma mesh. Warmer regions (orange–red) represent areas of elevated stress concentrated near the tumor core and along the tumor–brain interface, whereas cooler regions (blue) correspond to mechanically less stressed tissue. The colorbar indicates von Mises stress magnitude in Pascals.}
    \label{FIG:fig5}
\end{figure}

The von Mises stress map provided additional insight into the spatial heterogeneity of tumor-induced mechanical loads (Fig.~\ref{FIG:fig5}). Elevated stress values were localized around the tumor bulk and at the tumor–brain interface, particularly in convex regions of the boundary where curvature was highest. In contrast, stress dissipated gradually into the surrounding brain parenchyma, reflecting the biomechanical attenuation of tumor pressure. These stress “hot-zones” are consistent with expected regions of mass effect and may serve as candidate biomarkers for characterizing invasive tumor behavior. The von Mises stress map revealed distinct heterogeneity in the tumor–brain system. Elevated stress values clustered around the tumor mass and particularly at the tumor–brain interface, where boundary curvature was highest. Stress gradually dissipated into the surrounding parenchyma, reflecting biomechanical attenuation away from the lesion. These localized “stress hot-zones” align with expected regions of mass effect and may serve as candidate biomarkers for quantifying the invasive potential of gliomas.

\begin{figure}[!htbp]
    \centering
    \includegraphics[width=\linewidth]{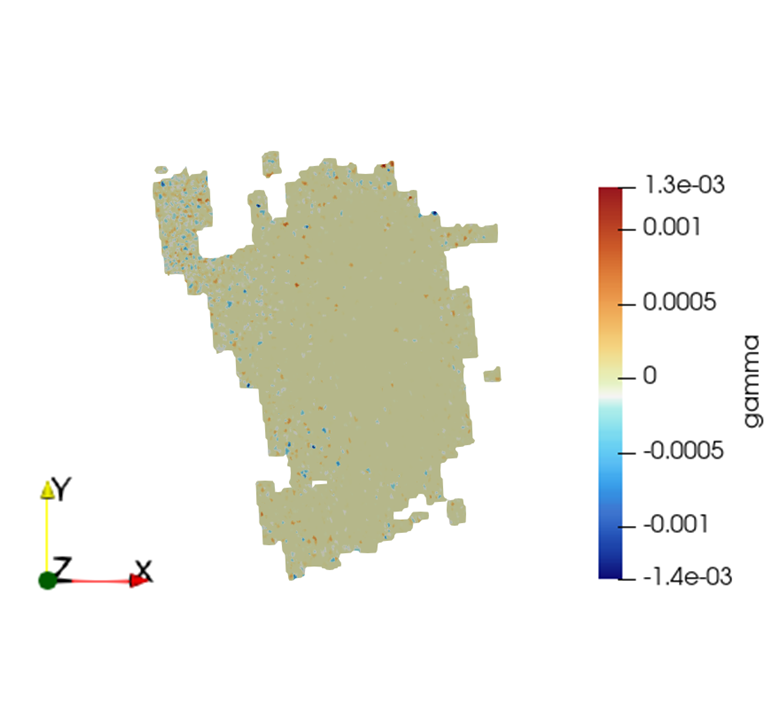}
    \caption{One of the surfaces obtained from the $\gamma$ field of the glioma patient simulation on the FEM model. Localized peaks at the tumor-brain interface appear in warmer regions (red-orange), while blue regions indicate mechanically stable zones. The spatial variability indicates biomechanical abnormalities induced by glioma.}
    \label{FIG:fig6}
\end{figure}

Analysis of the $\gamma$ field (Fig.~\ref{FIG:fig6} revealed pronounced spatial heterogeneity along the tumor–brain interface. Localized peaks corresponded to mechanically stressed boundary regions, while surrounding areas exhibited lower, more uniform values. This pattern reflects the irregular expansion forces exerted by the tumor and underscores the role of interface mechanics in shaping glioma-induced deformation. The heterogeneous distribution of $\gamma$ supports its potential as a candidate biomarker for quantifying tumor–tissue interactions.

\begin{figure}[!htbp]
    \centering
    \includegraphics[width=\linewidth]{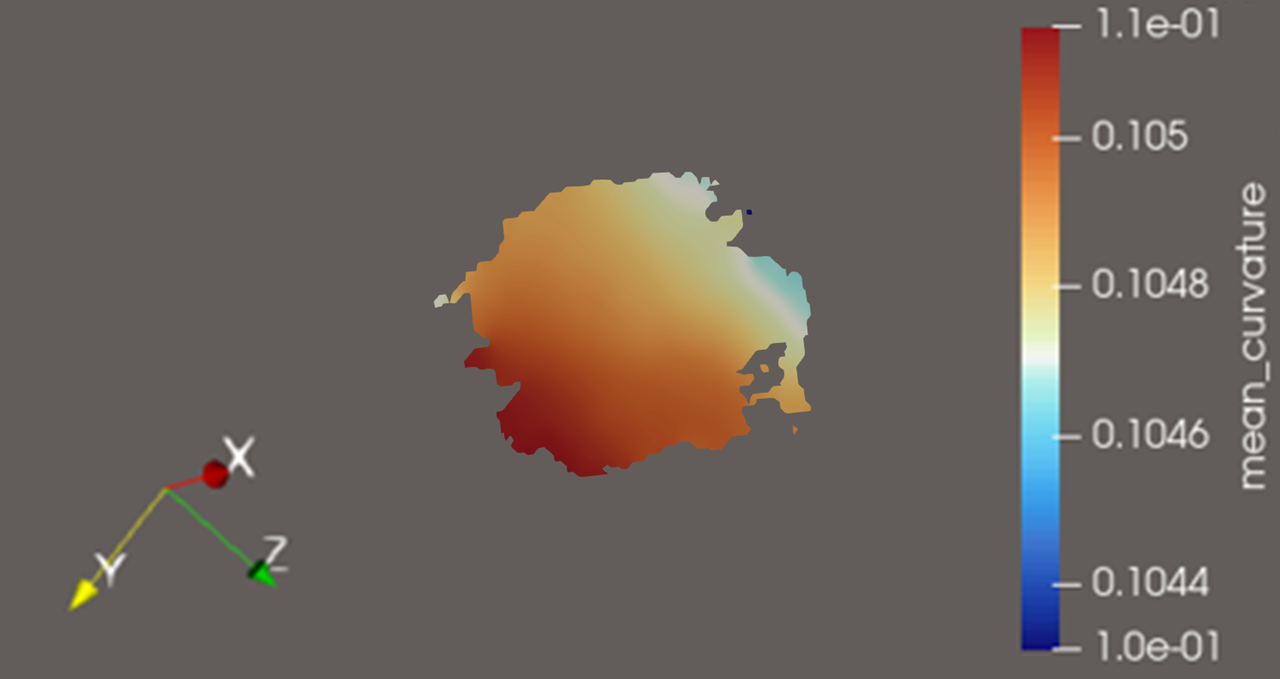}
    \caption{Surface map of mean curvature computed from the finite element mesh of a patient-specific glioma. Warmer colors (red–orange) highlight regions of increased curvature along the tumor boundary, whereas cooler regions (blue) indicate flatter surfaces. The curvature distribution reflects geometric heterogeneity at the tumor–brain interface, which influences local stress concentration and deformation patterns.}
    \label{FIG:fig7}
\end{figure}

Analysis of the mean curvature field (Fig.~\ref{FIG:fig7}) revealed substantial geometric heterogeneity along the tumor boundary. Areas of elevated curvature corresponded to convex regions of the glioma surface, which are mechanically predisposed to concentrate stress under expansion. In contrast, flatter regions exhibited lower curvature and more uniform mechanical loading. This geometric variability underscores how surface morphology modulates tumor–brain interactions and contributes to localized differences in biomechanical response.

\begin{figure}[!htbp]
    \centering
    \includegraphics[width=\linewidth]{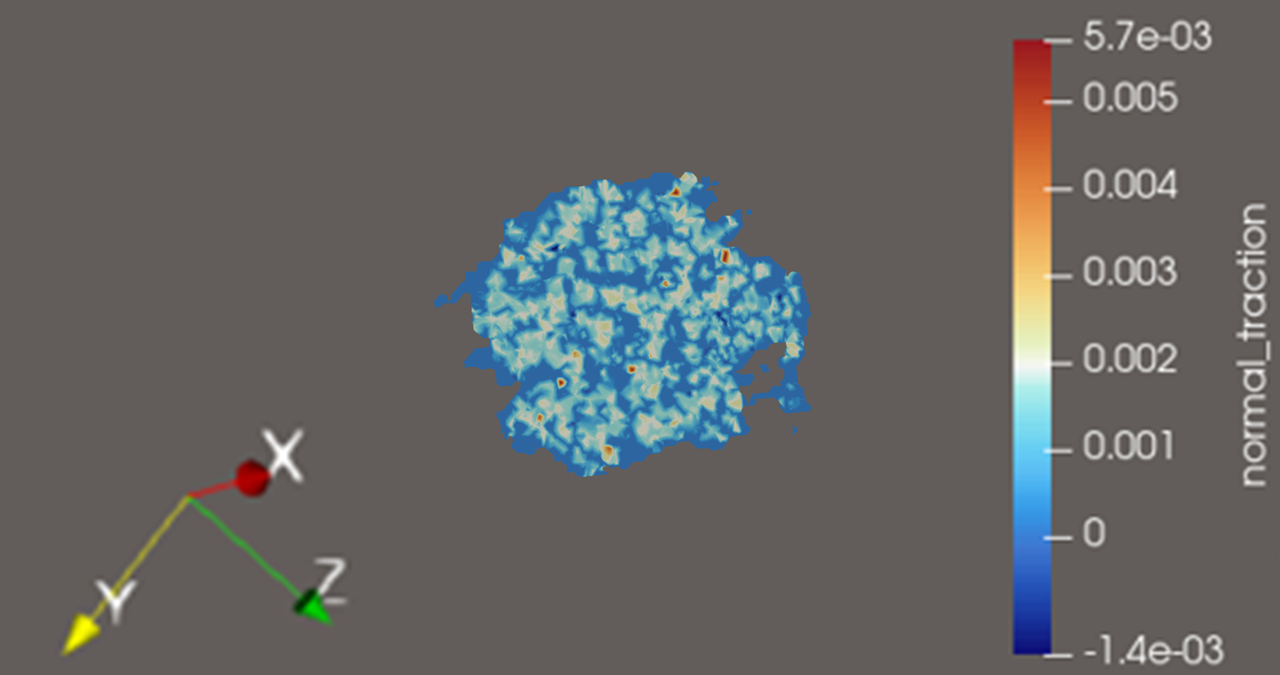}
    \caption{Surface distribution of normal traction derived from finite element simulation of a patient-specific glioma model. Warmer regions (red–orange) indicate localized peaks in interface loading, while cooler regions (blue) correspond to mechanically stable zones. The heterogeneous pattern highlights non-uniform stress transmission at the tumor–brain boundary.}
    \label{FIG:fig8}
\end{figure}

The normal traction analysis reveals pronounced spatial heterogeneity at the tumor--brain interface, reflecting uneven mechanical interactions induced by tumor expansion. Regions exhibiting elevated interface loading suggest localized mechanical imbalance, while comparatively uniform areas indicate stable tissue response (Fig.~\ref{FIG:fig8}). These patterns underscore the role of interface mechanics in capturing tumor-induced stress transfer and provide complementary insight into the biomechanical footprint of gliomas.

\section{Discussion}

This study introduces a novel pipeline that integrates deep learning-based MRI segmentation with patient-specific finite element modeling (FEM) to extract biomechanical biomarkers for glioma analysis. By simulating glioma-induced stress and deformation, our framework provides physically interpretable features that augment traditional radiomics and image-based assessment.

Prior research has demonstrated the value of FEA in modeling tumor-induced brain shifts and mass effect~\cite{wittek2007patient, mohamed2006deformable}. However, most approaches either rely on manually curated segmentations~\cite{miga2016computational} or lack integration with automated imaging pipelines. Recent studies have explored deep learning and radiomics for tumor characterization~\cite{isensee2021nnu, aerts2014decoding}, yet they often overlook the biomechanical context. Our framework bridges this gap by combining automated nnU-Net segmentation, anatomically-constrained mesh generation, and FEA-based simulation to generate novel, interpretable biomarkers.

This framework demonstrates a reproducible MRI-to-FEA pipeline for simulating tumor-induced brain mechanics. 
Key strengths of our approach include:  

\begin{itemize}
    \item \textbf{Reproducibility:} Implementation with open-source tools ensures transparency and broad accessibility.  
    \item \textbf{Scalability:} The pipeline supports high-resolution meshes, enabling simulations at clinically relevant detail.  
    \item \textbf{Clinical relevance:} Quantitative stress and displacement measures provide interpretable biomarkers that complement conventional radiomics.  
\end{itemize}

Despite these strengths, the present study has several limitations:  

\begin{itemize}
    \item \textbf{Simplified material properties:} Tissues were modeled as homogeneous, isotropic, and linearly elastic, which neglects the viscoelastic and anisotropic nature of brain tissue.  
    \item \textbf{Boundary condition assumptions:} Physiological constraints were approximated, and intracranial pressure dynamics were not explicitly modeled.  
\end{itemize}

Future work will address these limitations and extend the framework by:  

\begin{itemize}
    \item Incorporating multi-tissue modeling that explicitly accounts for tumor core, peritumoral edema, gray matter, and white matter.  
    \item Implementing nonlinear and viscoelastic constitutive models to better represent the complex mechanics of brain tissue.  
    \item Calibrating simulations with patient-specific data from MRE or indentation experiments to improve biological validity.  
    \item Leveraging GPU acceleration and parallel solvers for near real-time simulation in surgical and treatment planning contexts.  
\end{itemize}

Together, these directions position the proposed framework as a foundation for advancing physics-informed precision diagnostics and personalized treatment planning in neuro-oncology.

Despite its promise, this study has several limitations. First, the FEA assumes isotropic, homogeneous tissue properties and does not account for viscoelasticity or anisotropy in white matter. Second, simulations were static and did not model temporal tumor evolution or resection planning. Additionally, clinical endpoints such as survival and recurrence were not available for the full dataset, limiting outcome validation.

Future work will also focus on incorporating diffusion tensor imaging (DTI) to model anisotropic mechanical behavior~\cite{budday2015mechanical}, integrating tumor growth models~\cite{sorribes2019biomechanical}, and evaluating the pipeline on longitudinal and intraoperative data. Real-time simulation for surgical planning is another promising extension.

This work demonstrates that FEM-derived biomechanical properties provide complementary, clinically relevant information when fused with radiomics and deep learning. This integrative approach offers a step toward physics-informed precision diagnostics for glioma patients.

\section{Conclusion}

This study introduces a physics-informed framework that integrates clinical MRI with patient-specific finite element modeling to characterize the biomechanical footprint of gliomas. By simulating tumor-induced stress and deformation, the pipeline generates interpretable biomechanical properties for image-based analysis of gliomas. The method, grounded in open-source tools and validated against established mechanical benchmarks, underscores its potential for integration into translational neuro-oncology research. Importantly, the approach provides a computational complement to costly, time-intensive elastography while remaining extensible to multimodal and multiphysics applications. This work demonstrates an MRI-to-FEA pipeline that converts routine MRI into patient-specific biomechanical maps of stress and stiffness, consistent with MRE and AFM benchmarks, offering a scalable, noninvasive tool for glioma assessment and warranting additional validation.


\section*{Acknowledgments}
	We want to thank Professor Gerhard W. Dueck, Department of Computer Science, University of New Brunswick, Professor Xiaohong Joe Zhou, Dr. Qingfei Luo, Dr. Muge Karaman, and Dr. Kezhou Wang for the valuable discussion during this work.

\section*{Declaration of competing interest}
	The authors affirm that they have no financial conflicts of interest or personal affiliations that could have potentially influenced the research findings or interpretations presented in this study. MMR and EHB contributed equally to this work and share first authorship.

\section*{Data availability}
	The primary data underpinning the findings of this study are included in the main manuscript and supplementary materials. The license for the imaging dataset found at\\
 (https://xnat.bmia.nl/data/archive/projects/egd)\\
 and published in the following paper: \\
https://doi.org/10.1016/j.dib.2021.107191.. The relevant codes are available upon request from the corresponding author upon providing suitable reasons.

\section*{Supplementary Material}

\renewcommand{\thefigure}{S\arabic{figure}} 
\setcounter{figure}{0} 

\begin{figure*}[!h]
    \centering
    \includegraphics[width=\linewidth]{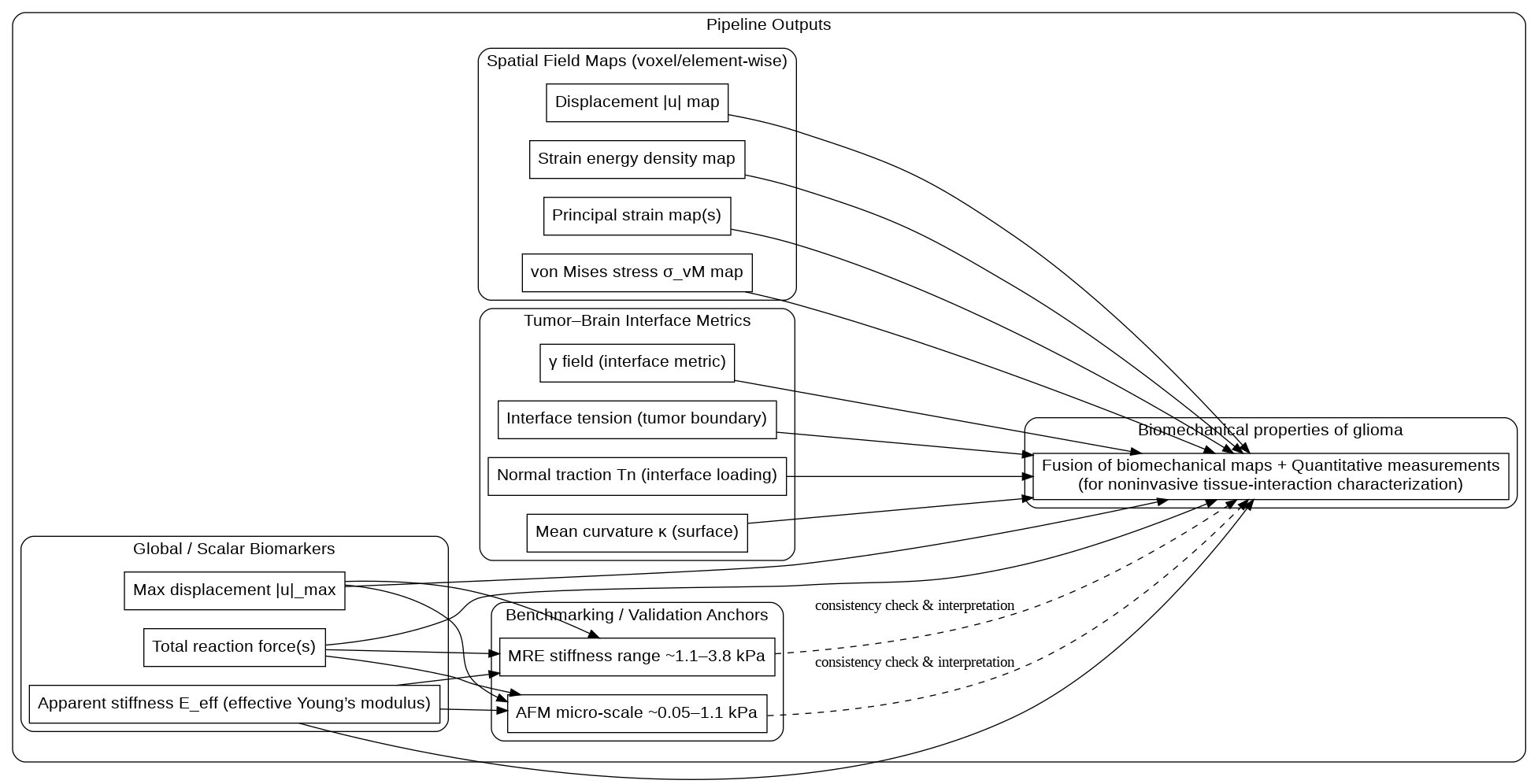}
    \caption{Overview of the biomechanical analysis pipeline outputs. The framework generates voxel-wise field maps (displacement, strain energy density, stress/stiffness/Young modulus, and von Mises stress), tumor–brain interface metrics ($\gamma$ field, normal traction, and surface curvature), and global biomarkers (apparent stiffness, reaction forces, and maximum displacement). These outputs are benchmarked against reference stiffness ranges from MRE and AFM and subsequently fused into a comprehensive set of biomechanical–radiomic descriptors for noninvasive characterization of glioma–tissue interactions.}
    \label{FIG:supp1}
\end{figure*}

Fig.~\ref{FIG:supp1} illustrates the hierarchy of biomechanical outputs derived from finite element simulations of tumor–brain interactions. The integration of spatial maps, boundary-specific interface measures, and global stiffness-related biomarkers provides a multi-scale feature set. Benchmarking against MRE and AFM stiffness ranges facilitates interpretation and validation, while fusion of these metrics into biomechanical radiomics enables robust, noninvasive characterization of glioma mechanical behavior.

\bibliographystyle{IEEEtran}
\bibliography{references}

\end{document}